\documentclass[11pt,a4paper]{article}

\usepackage[utf8]{inputenc}
\usepackage[T1]{fontenc}
\usepackage{lmodern}
\usepackage{microtype}
\usepackage{amsmath,amssymb,mathtools}
\usepackage{graphicx}
\usepackage{xcolor}
\usepackage{booktabs}
\usepackage{tabularx}
\usepackage{array}
\usepackage{caption}
\usepackage{enumitem}
\usepackage[numbers,sort&compress]{natbib}
\usepackage{tikz}
\usetikzlibrary{arrows.meta,positioning,fit,backgrounds,calc}
\usepackage[hidelinks]{hyperref}
\usepackage[margin=1in]{geometry}

\newcolumntype{Y}{>{\raggedright\arraybackslash}X}
\newcolumntype{P}[1]{>{\raggedright\arraybackslash}p{#1}}
\DeclareMathOperator*{\TopK}{TopK}
\DeclareMathOperator{\BM}{BM25}
\newcommand{\R}{\mathbb{R}}

\title{Bridging Common Data Models and AI: A Hybrid Neuro-Symbolic Architecture for Biomedical Interoperability}

\author{Ivo D. Dinov$^{1,2*}$
\& Simeone Marino$^{1}$\\ \small
$^{1}$Statistics Online Computational Resource (SOCR)\\
\small $^{2}$Michigan Center for Applied and Interdisciplinary Mathematics (MCAIM)\\
\small University of Michigan, Ann Arbor, MI 48109, USA\\
\small $^{*}$statistics@umich.edu\\
\small https://socr.umich.edu
}
\date{\today}

\begin{document}
\maketitle

\begin{abstract}
Biomedical interoperability is commonly pursued by transforming heterogeneous data into common data elements, controlled terminologies, ontologies, or common data models. These schema-first approaches remain indispensable for reproducible analysis, regulatory reporting, and explicit provenance, but they require costly early commitment to shared definitions and often lag behind rapidly changing, multimodal data. Modern representation models, large language models, retrieval-augmented generation, vector indexes, and knowledge graphs support a complementary form of semantic interoperability in which candidate correspondences and relevant records are identified at query time rather than exhaustively encoded before use. This article develops a rigorous hybrid framework for that transition. The framework distinguishes discoverability, semantic comparability, statistical comparability, and decision-grade reproducibility; formalizes data-element descriptions, probabilistic mapping relations, transformation rules, calibrated abstention, and hybrid retrieval; and separates federated search, federated statistical analysis, and federated model training. A reference architecture combines immutable source data, a minimal typed anchor, a semantic representation layer, an auditable mapping registry, policy-aware query planning, site-local execution, and protected aggregation. The framework does not treat vector proximity or language-model output as proof of semantic equivalence. Instead, AI components generate and rank hypotheses that must satisfy datatype, unit, value-domain, temporal, population, and provenance constraints and must be validated at the level required by the intended use. We specify an evaluation program covering mapping accuracy, calibration, retrieval validity, analytic fidelity, cross-site transportability, privacy, robustness, and operational burden. The resulting architecture provides a viable alternative to universal up-front harmonization for discovery and data onboarding while preserving structured models wherever exact semantics, estimands, and auditability are required.
\end{abstract}

\noindent\textbf{Keywords:} biomedical informatics; common data elements; common data models; large language models; representation learning; semantic interoperability; ontology alignment; vector search; federated analytics; provenance

\newpage

\section{Introduction}

Large-scale biomedical research depends on the ability to locate, interpret, combine, and analyze data generated by institutions that differ in their clinical workflows, instruments, coding practices, research protocols, populations, and governance requirements. The resulting interoperability problem is not merely a database-engineering problem. It is also a measurement problem: two variables may have similar labels but represent different constructs, time windows, specimen types, assay procedures, units, denominators, or missingness mechanisms. Conversely, two variables may use dissimilar labels while measuring the same underlying construct. Reliable data integration therefore requires explicit separation of syntactic compatibility, semantic comparability, and statistical interchangeability.

Common data elements (CDEs) \cite{sheehan2016improving}, controlled terminologies, ontologies, and common data models (CDMs) \cite{garza2016evaluating} address this problem by imposing shared representations before data are pooled or queried. The Observational Medical Outcomes Partnership (OMOP) CDM \cite{makadia2014transforming}, maintained by the Observational Health Data Sciences and Informatics community, provides a standardized structure and vocabulary system for observational health data and supports reusable analytical methods across heterogeneous databases \citep{Hripcsak2015OHDSI,Voss2015OMOP}. Ontology-informed models such as the Ontology-Based eXtensible (OBX) conceptual model and the Ontology for Biomedical Investigations (OBI) represent study designs, specimens, interventions, assays, and research processes with richer formal semantics \citep{Kong2011OBX,Bandrowski2016OBI}. These approaches have enabled reproducible multi-database research and remain central to the FAIR objective that data be findable, accessible, interoperable, and reusable \citep{Wilkinson2016FAIR}.

The principal cost of schema-first interoperability is \emph{early binding}: local meanings must be reconciled with a shared target before many downstream uses are known. Early binding is appropriate when the target construct is stable, the transformation is well specified, and the output will support confirmatory or regulated analysis. It is less efficient when investigators are exploring unfamiliar repositories, when novel modalities arrive faster than a CDM can evolve, when source metadata are incomplete, or when a local element has no faithful one-to-one target. In these settings, exhaustive up-front mapping can delay data use, encourage forced or lossy mappings, and obscure uncertainty behind apparently standardized fields.

Representation learning and large language models (LLMs) \cite{chang2024survey} enable a different operational pattern. Text, images, sequences, tabular metadata, and ontology concepts can be encoded into continuous representations that support semantic retrieval and candidate matching. Retrieval-augmented generation can constrain an LLM to an approved collection of CDEs, vocabulary concepts, or schema definitions, while a language model can re-rank candidates, classify the relation between source and target elements, propose explicit transformations, or translate a research question into a structured query plan \citep{Lewis2020RAG,Wang2025CDEMapper,Gilani2025CDEMapper,Liu2025Magneto}. Recent ontology-alignment systems similarly combine retrieval, contextual descriptions, and LLM reasoning rather than comparing every possible concept pair directly \citep{Giglou2024LLMs4OM,Song2026GenOM}. These methods make \emph{late binding} possible: semantic correspondences can be proposed and adjudicated when a concrete search or analysis requires them.

Late binding is not model-free. Embeddings and LLMs are highly parameterized statistical models whose behavior depends on training data, objectives, prompts, retrieved context, model version, and deployment environment. Nor does proximity in an embedding space establish that two measurements are interchangeable. An AI system may identify plausible semantic neighbors while remaining wrong about units, temporal anchoring, negation, granularity, value sets, or the causal role of a variable. The scientifically defensible alternative to universal schema-first harmonization is therefore not an unstructured vector store or an autonomous LLM. It is a hybrid, neuro-symbolic architecture in which probabilistic semantic methods generate and rank hypotheses, symbolic and statistical constraints test those hypotheses, humans adjudicate consequential ambiguity, and every accepted mapping remains versioned and auditable.

This article develops that architecture as a methodological and design framework rather than as a report of completed clinical validation. Its contributions are fourfold. \emph{First}, it separates CDEs, CDMs, ontologies, knowledge graphs, embeddings, and LLMs according to the distinct interoperability functions they perform. \emph{Second}, it formalizes AI-assisted data-element mapping and hybrid search with explicit relation types, transformation functions, uncertainty, abstention, and provenance. \emph{Third}, it distinguishes federated semantic search, federated statistical analysis, and federated model training and specifies the controls required for each. \emph{Fourth}, it provides an evaluation framework that links the strength of required evidence to the intended use, from exploratory discovery to decision-grade analysis.

\section{Scope, Terminology, and Interoperability Levels}

\emph{Distinct roles of CDEs, CDMs, ontologies, and AI representations.}
The terms used in biomedical harmonization are often treated as interchangeable even though they solve different problems. A CDE is a precisely specified data element, generally including a definition, datatype, question or field label, and permissible values. A CDM specifies a reusable data organization, conventions, and vocabulary bindings that permit common analytical code to operate across conforming databases. An ontology supplies formally identified classes and relations intended to support consistent meaning and, in some cases, logical inference. A knowledge graph instantiates entities and relations, often by combining ontology terms with observational or curated assertions. An embedding is a learned numerical representation optimized for a task or pretraining objective. An LLM is a generative or discriminative statistical model that can interpret and produce language-like representations, but it does not itself confer authoritative semantics.

\begin{table}[ht]
\centering
\small
\caption{Interoperability artifacts and their primary scientific roles.}
\label{tab:terminology}
\begin{tabularx}{\textwidth}{@{}P{2.7cm}Y Y Y@{}}
\toprule
\textbf{Artifact} & \textbf{Primary role} & \textbf{Principal strength} & \textbf{Principal limitation} \\
\midrule
Common data element & Standardizes a defined variable and its allowed representation & Precise, reusable data collection and interpretation & Coverage is incomplete; adoption and local mapping are labor intensive \\
Common data model & Standardizes database structure, conventions, and often vocabularies & Reusable queries and analytic code across conforming sites & ETL can be costly and may lose source-specific context \\
Ontology or terminology & Identifies concepts and relations in a shared semantic system & Explicit identifiers, definitions, hierarchy, and possible logical inference & Curation, version alignment, and cross-ontology matching remain difficult \\
Knowledge graph & Represents linked entities, observations, and provenance & Supports graph traversal and contextual reasoning & Quality depends on entity resolution and assertion provenance \\
Embedding model & Maps content to a vector space for retrieval or prediction & Scalable semantic similarity and multimodal representation & Distance is task dependent and does not prove equivalence \\
Large language model & Interprets descriptions, proposes mappings, and generates structured plans & Flexible contextual reasoning and low-shot adaptation & May hallucinate, vary across versions, and express uncalibrated confidence \\
Hybrid neuro-symbolic system & Combines learned representations with controlled identifiers, rules, and validators & Balances recall, flexibility, explicit constraints, and auditability & Requires careful orchestration, validation, and lifecycle governance \\
\bottomrule
\end{tabularx}
\end{table}

The distinction is operationally important. A model may correctly retrieve semantically related variables without determining whether they are analytically substitutable. A terminology may establish that two labels denote related concepts without specifying how their numerical values should be converted. A CDM may align table structure while leaving residual heterogeneity in source coding, measurement practice, or missingness. No single artifact resolves all layers of interoperability.

\emph{From discoverability to decision-grade reproducibility}.
A rigorous architecture should calibrate the required evidence to the intended use. We distinguish four levels.

{\bf{Level I: discoverability.}}
The system must retrieve potentially relevant datasets, variables, records, or studies with high recall. Approximate semantic similarity is useful, and false positives can be tolerated if results are clearly labeled as candidates.

{\bf{Level II: semantic comparability.}}
The system must determine how two elements are related: equivalent, broader, narrower, overlapping, merely associated, or unrelated. Definitions, value domains, units, methods, populations, and temporal context become necessary. AI can propose relations, but accepted assertions require rule-based checks and, for ambiguous cases, expert review.

{\bf{Level III: statistical comparability.}}
The system must establish that values can be combined in a specified analysis. This level requires explicit transformations, compatible measurement scales, common denominators, aligned time origins and windows, understood missingness, and a defensible relationship to the estimand. Semantic similarity alone is insufficient.

{\bf{Level IV: decision-grade or regulatory reproducibility.}}
The system must provide version-locked definitions, validated transformations, complete lineage, controlled execution, reproducible outputs, and documented performance under the relevant population and operating conditions. AI components may assist, but their outputs must be bounded by validated procedures and change control.

This hierarchy prevents a common category error: using a discovery-quality semantic match as if it were analysis-quality harmonization. The architecture developed below intentionally permits different degrees of late binding at different levels. Discovery may remain probabilistic; confirmatory analysis may not.

\section{Structured Common Data Models}

\emph{Structured models as scientific infrastructure}.
OMOP demonstrates the value of a shared relational representation, standardized vocabularies, and reusable analytical tooling for observational health research \citep{Hripcsak2015OHDSI,Voss2015OMOP}. Its contribution is not simply that heterogeneous data are placed in tables. The CDM also encodes conventions governing how clinical events, eras, observations, measurements, and source concepts are represented. This common representation makes distributed analyses more reproducible because the same analytical package can be executed at multiple sites whose source systems differ.

OBX and OBI address a related but distinct problem. OBX was developed as an ontology-informed conceptual framework for clinical research data in ImmPort, including study design, subjects, specimens, interventions, and assays \citep{Kong2011OBX}. OBI provides formally defined terms for investigations and reuses interoperable ontology resources from the OBO ecosystem \citep{Smith2007OBO,Bandrowski2016OBI}. These models are not accurately characterized as merely rigid relational schemas. Their ontology-informed design is explicitly intended to support extensibility. The practical burden arises from curating definitions, maintaining identifiers and relations, implementing those semantics in operational databases, and aligning locally observed data to shared concepts.

Controlled terminologies and resources such as the Unified Medical Language System help reconcile lexical variation across biomedical vocabularies \citep{Bodenreider2004UMLS}. Exchange standards such as FHIR provide resource-oriented interfaces through which clinical information and applications can interoperate \citep{Mandel2016SMARTFHIR}. Provenance models such as W3C PROV describe entities, activities, and agents involved in data derivation \citep{Moreau2013PROV}. These standards remain valuable in an AI-enhanced architecture because they provide stable identifiers, machine-verifiable constraints, and exchange contracts that learned representations do not supply.

\emph{The actual limitations of schema-first harmonization.}
The limitations of structured harmonization should be stated precisely. Large relational tables are not inherently incapable of scaling, and ontology-based models are not inherently inflexible. The more consequential limitations concern semantic coverage, implementation burden, and the timing of commitment.

First, early mapping is expensive when source metadata are sparse or when a target concept does not yet exist. A local variable may encode several ideas in one field, whereas a target model separates them; the reverse may also occur. One-to-many, many-to-one, conditional, or lossy transformations are common, but mapping pipelines often record only the final target field and omit the rationale and residual information loss.

Second, new modalities frequently enter as files or objects whose scientifically useful content is not captured by a small set of tabular fields. Imaging, waveforms, digital pathology, free-text notes, genomic sequences, and high-dimensional assay outputs require modality-specific representations. A CDM can register these objects and their metadata, but exhaustive predefinition of every derived feature is neither necessary nor desirable.

Third, institutional variation persists after structural standardization. Different sites may use the same concept identifier under different documentation thresholds, measurement protocols, or clinical workflows. A common code does not guarantee measurement invariance, and an exact SQL predicate can hide rather than eliminate this heterogeneity.

Fourth, schema and vocabulary updates are governed processes. That governance is a strength for stable analysis, but it can be slower than exploratory science. Researchers need ways to discover relevant variables and test candidate alignments before a community has reached consensus on a permanent standard.

Finally, structured models usually privilege explicit fields. Clinically meaningful evidence may be distributed across narrative text, image content, longitudinal patterns, and relationships among entities. AI representations can expose this latent information for retrieval and hypothesis generation, provided that the source evidence remains available for verification.

\begin{table}[ht]
\centering
\small
\caption{Failure modes of universal up-front harmonization and the appropriate role of AI.}
\label{tab:failuremodes}
\begin{tabularx}{\textwidth}{@{}P{3.0cm}Y Y@{}}
\toprule
\textbf{Failure mode} & \textbf{AI-enabled contribution} & \textbf{Requirement that remains} \\
\midrule
Lexically different but semantically related variables & Dense retrieval and terminology-aware entity linking can generate candidate matches & Relation type, units, value domain, and transformation must be verified \\
Novel or sparsely documented data types & Multimodal encoders can index content before a complete target schema exists & Raw object, acquisition metadata, and provenance must remain accessible \\
Large target vocabularies or CDE repositories & Retrieve-then-rerank pipelines reduce the comparison space and reviewer burden & A no-match option and human adjudication are needed to prevent forced mappings \\
Natural-language research questions & LLMs can propose structured predicates, concept sets, and query plans & Compiled plans require validation, authorization, and reproducible execution \\
Cross-site discovery & A shared query representation can be executed against site-local semantic indexes & Scores must be calibrated and disclosure rules enforced locally \\
Federated modeling & Local training and protected aggregation can avoid centralizing raw records & Federated learning is not itself a privacy guarantee and does not solve semantic heterogeneity \\
\bottomrule
\end{tabularx}
\end{table}

\section{AI-Mediated Alternatives to Universal Early Binding}

\emph{Semantic catalogs and representation-based search.}
A semantic catalog extends a conventional data catalog by indexing rich descriptions of datasets, variables, documents, images, specimens, assays, and derived products. Domain-specific language models such as ClinicalBERT, BioBERT, PubMedBERT, and SapBERT demonstrate that biomedical and clinical pretraining can improve the representation of specialized language and concept synonyms \citep{Alsentzer2019ClinicalBERT,Lee2020BioBERT,Gu2022PubMedBERT,Liu2021SapBERT}. Multimodal foundation models extend the same principle to combined image and text tasks \citep{Moor2023GMAI,Zhang2024BiomedGPT}, while protein language models illustrate how sequence data can be represented in learned spaces that capture aspects of biological structure and function \citep{Rives2021Protein}.

The principal value of these models for harmonization is not autonomous interpretation. It is candidate generation. A semantic catalog can retrieve variables whose labels differ but whose definitions, values, or surrounding metadata are similar. It can locate studies containing related phenotypes, identify documents that mention a concept without using its preferred term, and connect an image-derived pattern to reports or cohorts with similar descriptions. Approximate nearest-neighbor methods such as hierarchical navigable small-world graphs make high-dimensional retrieval computationally practical \citep{Malkov2020HNSW}.

Representations should be generated from more than a column name. A defensible semantic descriptor includes the definition, datatype, unit, permissible values, example values or distributions when permitted, instrument or acquisition method, population or specimen context, temporal role, parent form or table, neighboring variables, and provenance. The representation model and every preprocessing step must be versioned because changing the serializer, encoder, or source metadata changes the geometry of the index.

\emph{Retrieve, re-rank, validate, and abstain.}
A scalable mapping system should not ask an LLM to choose freely from an unrestricted ontology or invent identifiers. Instead, a lexical and dense retriever should first produce a small candidate set from an approved, versioned target collection. A cross-encoder or LLM may then re-rank those candidates and classify the semantic relation between each source and target. Retrieval-augmented systems preserve a direct link to the definitions used in the decision and reduce, although they do not eliminate, unsupported generation \citep{Lewis2020RAG}.

Recent CDE-mapping systems exemplify this pattern by combining lexical retrieval, embeddings, LLM-based ranking or reasoning, and human review \citep{Wang2025CDEMapper,Gilani2025CDEMapper}. Magneto similarly separates efficient candidate retrieval from LLM-based re-ranking for schema matching and includes biomedical benchmarks \citep{Liu2025Magneto}. Ontology-alignment studies use related retrieve-and-match strategies and show that structural context and generated descriptions can improve candidate discrimination \citep{Giglou2024LLMs4OM,Song2026GenOM}. These results support the feasibility of AI-assisted mapping, but they do not justify unattended acceptance. Performance depends on the target resource, domain, metadata quality, model, prompt, and evaluation set.

A production system must include an explicit \emph{no appropriate target} outcome. It should also distinguish equivalence from broader, narrower, overlapping, and merely related concepts. Forced one-to-one mappings create false standardization and can be more damaging than leaving an element unmapped. High-confidence automation is appropriate only after probabilities have been calibrated on representative, independently adjudicated mappings and after deterministic compatibility checks have passed.

\emph{Constrained LLM query compilation}.
An LLM can also serve as a query compiler. Given a research question, a governed compiler can retrieve candidate concepts and variables, construct a structured query plan, expose assumptions to the user, and translate approved components into SQL, SPARQL, FHIR search parameters, or a federated analysis specification. The generated plan should contain only identifiers and operations permitted by a machine-readable grammar. It should be validated against the current schema, terminology version, access policy, and type system before execution.

This role is materially different from allowing an LLM to answer a clinical or scientific question directly. The model proposes a transparent intermediate representation that can be inspected, tested, versioned, and replayed. For example, the compiler may translate ``participants with persistent orofacial pain and inflammatory imaging features'' into a set of candidate phenotype concepts, temporal criteria, note-retrieval terms, image-index constraints, and exclusion rules. Investigators can then review the proposed concept sets and thresholds before any site executes the query.

\emph{Neuro-symbolic integration rather than vector-only replacement}.
Knowledge graphs and ontologies remain useful because they encode relation types, identifiers, constraints, and provenance in forms that can be queried and validated \citep{Hogan2021KnowledgeGraphs}. Embeddings complement these structures by retrieving semantically plausible entities and by representing content that is difficult to enumerate symbolically. A neuro-symbolic system uses each representation for the task it performs well: vectors for recall and similarity; graphs and terminologies for explicit relations; rules for datatype, unit, and policy checks; statistical procedures for calibration and uncertainty; and humans for unresolved scientific judgment.

Therefore, our central design principle is
\emph{``Vector proximity and language-model agreement are evidence for a candidate correspondence, not proof of semantic equivalence or analytic interchangeability.''}

\section{AI-Assisted Harmonization Model}

\emph{Semantic descriptors and versioned representations}.
Let $a$ denote a local data element. Its semantic descriptor is represented as
\begin{equation}
\sigma(a)=\bigl(n_a,d_a,\tau_a,u_a,V_a,\ell_a,\pi_a,m_a,\rho_a\bigr),
\label{eq:descriptor}
\end{equation}
where $n_a$ is the source label, $d_a$ is a definition or contextual description, $\tau_a$ is the datatype and measurement scale, $u_a$ is the unit, $V_a$ is the value domain or permissible-value set, $\ell_a$ is the temporal role and observation window, $\pi_a$ is the population, specimen, or anatomical context, $m_a$ is the acquisition or measurement method, and $\rho_a$ is provenance. Additional components may encode missing-value semantics, parent-form context, neighboring variables, and summary distributions when policy permits.

A versioned encoder $f_{\theta,v}$ maps a serialized descriptor or source object to a representation
\begin{equation}
z_a=f_{\theta,v}\!\left(\operatorname{serialize}\{\sigma(a)\}\right)\in\R^d.
\label{eq:embedding}
\end{equation}
The version $v$ includes the model checkpoint, tokenizer, preprocessing, serialization template, and configuration. Reproducibility requires retaining either the original descriptor or a content hash, because the vector alone is neither interpretable nor sufficient to regenerate the mapping decision.

\emph{Candidate generation and relation-aware mapping.}
Let $\mathcal{T}$ be a versioned target collection of CDEs, schema elements, or ontology concepts. A retriever creates a candidate set
\begin{equation}
\mathcal{C}_K(a)=\TopK_{b\in\mathcal{T}}
\left[
 w_d\cos(z_a,z_b)+
 w_l\BM\{\sigma(a),\sigma(b)\}+
 w_o s_{\mathrm{ont}}(a,b)
\right],
\label{eq:candidates}
\end{equation}
where the dense, lexical, and ontology-aware components may be combined by a learned ranker or by a pre-specified ensemble. The coefficients are task-specific and must be estimated or tuned on training data distinct from final evaluation data.

For each candidate $b\in\mathcal{C}_K(a)$, a constrained model returns
\begin{equation}
G_{\phi,v_G}(a,b,\mathcal{K})=(\hat r_{ab},\hat g_{ab},q_{ab},e_{ab}),
\label{eq:relation}
\end{equation}
where $\mathcal{K}$ is the retrieved authoritative context; $\hat r_{ab}$ belongs to
\begin{equation}
\mathcal{R}=\{\text{equivalent},\text{narrower},\text{broader},\text{overlapping},\text{related},\text{none}\};
\end{equation}
$\hat g_{ab}$ is a proposed transformation, such as a unit conversion, value-set crosswalk, aggregation, decomposition, or temporal recoding; $q_{ab}$ is a model score; and $e_{ab}$ is a structured explanation that cites the source and target fields used. The explanation is an audit aid, not an independent proof of correctness.

Raw model scores should not be interpreted as probabilities. Let $\tilde p_{ab}=c(q_{ab})$ denote a probability obtained by an externally fitted calibration function $c$ on adjudicated validation data \citep{Guo2017Calibration}. Automated acceptance may then be defined by
\begin{equation}
\begin{split}
\tilde p_{ab} &\geq \tau,\\
\tilde p_{ab}-\tilde p_{a(2)} &\geq \Delta,\\
C_{\mathrm{type}}(a,b)&=C_{\mathrm{unit}}(a,b)=C_{\mathrm{value}}(a,b)
=C_{\mathrm{time}}(a,b)=1,
\end{split}
\label{eq:accept}
\end{equation}
where $\tilde p_{a(2)}$ is the second-highest calibrated candidate probability and the $C$ terms are deterministic compatibility checks. Thresholds $\tau$ and $\Delta$ must be chosen according to the cost of false acceptance, not merely to maximize average accuracy. Elements that fail these criteria are routed to review or remain unmapped.

An accepted mapping is not only a pair $(a,b)$. It is an auditable assertion
\begin{equation}
\mu_{ab}=\bigl(a,b,\hat r_{ab},\hat g_{ab},\tilde p_{ab},v_f,v_G,v_{\mathcal{T}},h_{\mathcal{K}},h_{\mathrm{prompt}},r_{\mathrm{review}},t\bigr),
\label{eq:mappingrecord}
\end{equation}
which records model and target versions, hashes of retrieved context and prompt template, review status, reviewer or adjudication process, and timestamp. This mapping registry is a first-class research object. It permits later re-evaluation when a terminology, model, or scientific definition changes.


\emph{Simulated Proof-of-Concept: Multimodal Imaging Phenotype Mapping}.
To demonstrate the end-to-end execution of this mathematical pipeline, consider a simulated proof-of-concept involving a multimodal imaging phenotype. A local institution seeks to map a variable $a$ representing ``radiographic inflammatory sacroiliitis'' to a standardized target collection $\mathcal{T}$, such as the OMOP CDM combined with SNOMED CT. 

Under Equation~\eqref{eq:descriptor}, the local element $a$ is serialized as 

$$\sigma(a) = (\text{``SI\_joint\_edema''}, \text{``Bone marrow edema at sacroiliac joint on MRI''},\text{boolean},$$
$$\text{N/A}, \{0,1\}, \text{baseline\_imaging}, \text{human\_sacroiliac\_joint}, \text{MRI\_STIR\_sequence},\rho_a).$$

This descriptor is embedded into a dense vector $z_a \in \mathbb{R}^d$ via a multimodal vision-language encoder,
Equation~\eqref{eq:embedding}. 

During candidate generation, Equation~\eqref{eq:candidates}, the retriever scans $\mathcal{T}$ and returns a bounded candidate set $\mathcal{C}_K(a)$. The top-ranked candidate $b$ matches a target concept for ``Active sacroiliitis (disorder)'' (SNOMED CT \texttt{70500005}). The neuro-symbolic framework then passes the pair $(a, b)$ alongside retrieved authoritative context $\mathcal{K}$ to the constrained model, Equation~\eqref{eq:relation}, returning $G_{\phi,v_G}(a,b,\mathcal{K}) = (\text{narrower}, \hat g_{ab}, q_{ab}, e_{ab})$. The relation is classified as \textit{narrower} because the local element specifically requires MRI evidence, whereas the target SNOMED concept encompasses both clinical and radiographic definitions. The transformation $\hat g_{ab}$ is defined as a logical projection from the imaging-derived boolean to the broader disorder concept. 

The raw score $q_{ab}$ is calibrated to $\tilde p_{ab} = 0.88$. Assuming automated acceptance thresholds of $\tau = 0.90$ and $\Delta = 0.10$, the first condition in Equation~\eqref{eq:accept} fails. Consequently, the pipeline bypasses automated acceptance and escalates the mapping to manual review. A human adjudicator confirms the \textit{narrower} relation, annotates the transformation, and the system writes an immutable, auditable assertion record $\mu_{ab}$ into the mapping registry, Equation~\eqref{eq:mappingrecord}. This exemplifies the system's calibrated abstention: rather than forcing a lossy equivalence, the architecture preserves the semantic distinction and records the transformation logic for downstream reproducibility.

Next, the neuro-symbolic framework passes the pair $(a, b)$ alongside retrieved authoritative context $\mathcal{K}$ to the constrained model in Equation~\eqref{eq:relation}, returning 
$$G_{\phi,v_G}(a,b,\mathcal{K}) = (\text{equivalent}, \hat g_{ab}, q_{ab}, e_{ab}),$$
where $\hat g_{ab}$ is instantiated as the identity transformation function (as both elements naturally convey mass-per-volume concentrations in mg/dL), and $q_{ab}$ represents the raw alignment score. This score is converted by the calibration function $c(q_{ab})$ to a true probability $\tilde p_{ab} = 0.94$. Supposing the automated filters are parameterized with strict acceptance thresholds of $\tau = 0.90$ and $\Delta = 0.15$ (with the next-best candidate evaluating to a distinct $\tilde p_{a(2)} = 0.65$), and because all structural type, unit, and domain compatibility checks evaluate perfectly to unity ($C_{\mathrm{type}} = C_{\mathrm{unit}} = C_{\mathrm{value}} = C_{\mathrm{time}} = 1$), the programmatic conditions in Equation~\eqref{eq:accept} are fully satisfied. Consequently, the pipeline bypasses manual review escalation and writes an immutable, auditable assertion record $\mu_{ab}$ directly into the mapping registry according to Equation~\eqref{eq:mappingrecord}, establishing cryptographic and versioned provenance for downstream reproducibility.

\emph{Similarity cannot certify interchangeability.}
Even a high-quality encoder does not define analytic equivalence. If $f_{\theta,v}$ is non-injective, distinct descriptors can map to the same or nearly identical vectors. If it is injective over a finite corpus, the learned metric still reflects a training objective rather than a logical theory of measurement. Therefore,
\begin{equation}
\|z_a-z_b\|\leq \epsilon
\quad\not\Longrightarrow\quad
\sigma(a)\equiv\sigma(b)
\quad\not\Longrightarrow\quad
Y_a\text{ and }Y_b\text{ are statistically exchangeable}.
\end{equation}
For example, ``serum glucose,'' ``fasting serum glucose,'' and ``two-hour oral glucose tolerance'' may be close in a biomedical embedding space but are not interchangeable without explicit timing and protocol information. The same principle applies to image-derived phenotypes, biospecimen assays, and questionnaire scores. This non-equivalence is why the architecture retains typed metadata, transformation functions, and use-specific validation.

\emph{Hybrid retrieval with hard constraints}.
Let a query $q$ contain structured predicates $P_q$, governance constraints $A_q$, and one or more semantic representations. A hybrid retrieval result is
\begin{equation}
\mathcal{H}_k(q)=
\TopK_{x\in\mathcal{D}:P_q(x)=1,\,A_q(x)=1}
\left[
\alpha s_{\mathrm{dense}}(q,x)+
\beta s_{\mathrm{lex}}(q,x)+
\gamma s_{\mathrm{ont}}(q,x)+
\delta s_{\mathrm{cross}}(q,x)-
\lambda U(q,x)
\right],
\label{eq:hybridsearch}
\end{equation}
where $U(q,x)$ penalizes structural metadata gaps, alignment uncertainty, and distributional anomalies. Specifically, for an asset or record $x$ whose semantic mapping to target definitions relies on a collection of local elements $a$, let $\tilde p_{ab}$ represent the corresponding calibrated mapping probability from Equation~\eqref{eq:accept}, and let $M(x) \in [0,1]$ represent the ratio of missing or unpopulated structural fields within its underlying semantic descriptor $\sigma(a)$ (such as an unrecorded measurement protocol $m_a$ or an undefined value domain $V_a$). To implement a safety-first bound matching the requirements of Level III and Level IV interoperability, the penalty function is operationalized as:
\begin{equation}
U(q,x) = w_u (1 - \tilde p_{ab}) + w_m M(x) + w_{\mathrm{ood}} D_{\mathrm{KL}}(z_x \parallel \mathcal{P}_{\mathrm{train}}),
\label{eq:uncertainty_penalty}
\end{equation}
where the first term scales inversely with mapping confidence, $M(x)$ captures semantic descriptive missingness, and $D_{\mathrm{KL}}(z_x \parallel \mathcal{P}_{\mathrm{train}})$ computes the Kullback-Leibler divergence of the local record's embedding vector $z_x$ from the operational baseline training distribution $\mathcal{P}_{\mathrm{train}}$ to detect out-of-distribution inputs. By adjusting the non-negative regularization hyperparameters $(w_u, w_m, w_{\mathrm{ood}})$, system operators can aggressively down-rank data sources exhibiting high structural opacity or significant semantic drift, ensuring that ambiguous variables do not corrupt federated statistical aggregates.

Structured and policy predicates are hard filters rather than weak terms in the similarity score. A record that fails consent, role-based access, age, date, specimen, or study criteria cannot be rescued by semantic similarity. The ranking coefficients and uncertainty function require validation for each retrieval task.

\section{Reference Architecture}

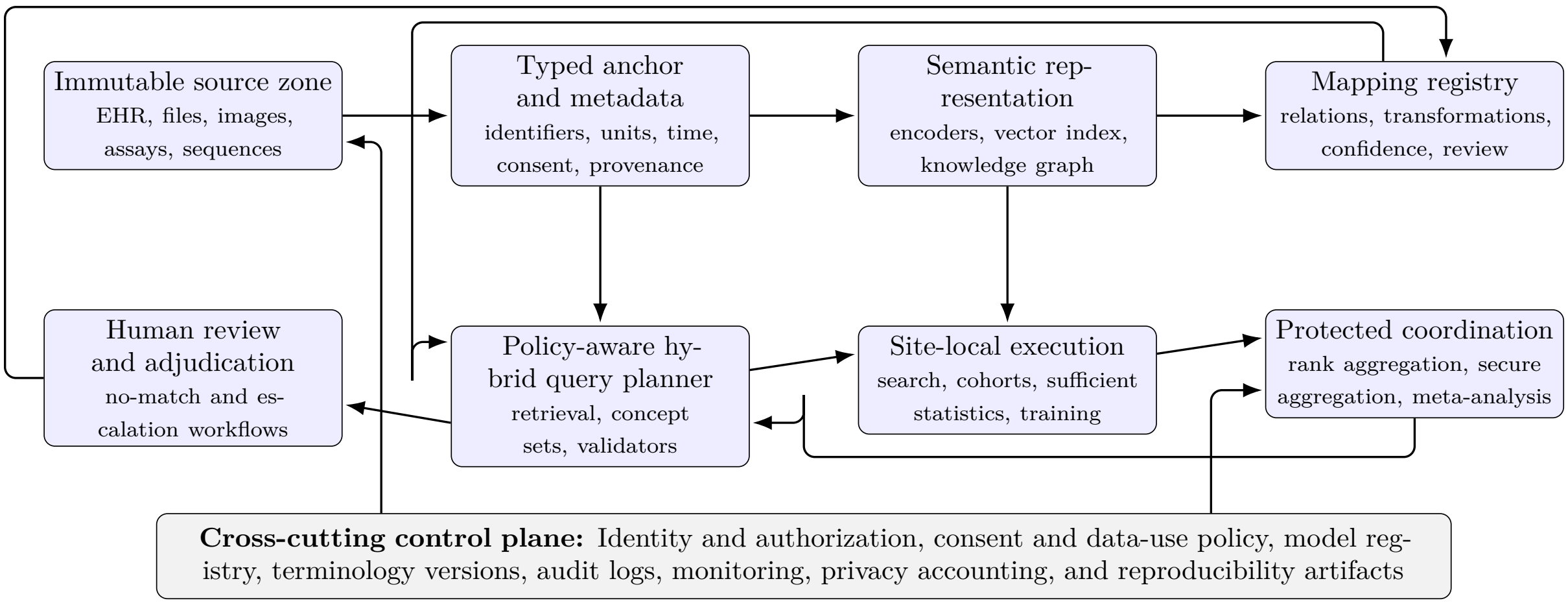
\begin{figure}[ht]
\centering
\resizebox{\textwidth}{!}{%
\begin{tikzpicture}[
    node distance=1.6cm and 1.4cm,
    box/.style={rectangle, draw, rounded corners, align=center, minimum height=1.3cm, text width=3.6cm, fill=blue!7, font=\small},
    wide/.style={rectangle, draw, rounded corners, align=center, minimum height=1.1cm, text width=16.5cm, fill=gray!10, font=\small},
    arrow/.style={-{Latex[length=2.5mm]}, thick, shorten >=1pt},
    route/.style={rounded corners=4pt} 
]

\node[box] (source) {Immutable source zone\\ \scriptsize EHR, files, images, assays, sequences};
\node[box, right=of source] (anchor) {Typed anchor and metadata\\ \scriptsize identifiers, units, time, consent, provenance};
\node[box, right=of anchor] (semantic) {Semantic representation\\ \scriptsize encoders, vector index, knowledge graph};
\node[box, right=of semantic] (registry) {Mapping registry\\ \scriptsize relations, transformations, confidence, review};

\node[box, below=1.8cm of source] (review) {Human review and adjudication\\ \scriptsize no-match and escalation workflows};
\node[box, below=1.8cm of anchor] (planner) {Policy-aware hybrid query planner\\ \scriptsize retrieval, concept sets, validators};
\node[box, below=1.8cm of semantic] (executor) {Site-local execution\\ \scriptsize search, cohorts, sufficient statistics, training};
\node[box, below=1.8cm of registry] (aggregate) {Protected coordination\\ \scriptsize rank aggregation, secure aggregation, meta-analysis};

\path ($(review.south west)!0.5!(aggregate.south east)$) + (0,-1.6cm) node[wide] (governance) {
    \textbf{Cross-cutting control plane:} Identity and authorization, consent and data-use policy, model registry, terminology versions, audit logs, monitoring, privacy accounting, and reproducibility artifacts
};

\coordinate (gap12) at ($ (review.east)!0.5!(planner.west) $);
\coordinate (gap12_L) at ($ (gap12) + (-0.2,0) $); 
\coordinate (gap12_R) at ($ (gap12) + (0.2,0) $);  
\coordinate (gap23) at ($ (planner.east)!0.5!(executor.west) $);
\coordinate (gap34) at ($ (executor.east)!0.5!(aggregate.west) $);


\draw[arrow] (source) -- (anchor);
\draw[arrow] (anchor) -- (semantic);
\draw[arrow] (semantic) -- (registry);
\draw[arrow] (anchor) -- (planner);
\draw[arrow] (semantic) -- (executor);

\draw[arrow] (planner.190) -- (review.350);
\draw[arrow] (planner.10) -- (executor.170);
\draw[arrow] (executor.10) -- (aggregate.170);

\draw[arrow, route] (aggregate.south) -- ++(0,-0.5) -| (gap23) |- (planner.350);

\draw[arrow, route] (registry.120) -- ++(0,0.5) -| (gap12_R) |- (planner.160);

\draw[arrow, route] (review.west) -- ++(-0.5,0) |- ($(source.north) + (0,0.7)$) -| (registry.60);

\draw[arrow, route] (governance.north -| gap12_L) |- (source.350);

\draw[arrow, route] (governance.north -| gap34) |- (aggregate.190);

\end{tikzpicture}%
}
\caption{Hybrid neuro-symbolic architecture. Raw data and direct identifiers remain site-local by default. AI components support semantic discovery and candidate mapping, while typed metadata, policy checks, provenance, review, and protected federated execution constrain their use.}
\label{fig:architecture}
\end{figure}

Figure~\ref{fig:architecture} presents a reference architecture that supports both structured and late-bound interoperability. The architecture is organized around a site-local data plane, a semantic and mapping plane, a query and analytics plane, and a cross-cutting governance and provenance plane.

\emph{Architecture Workflow and Feedback Loops.}
The operational workflow depicted in Figure~\ref{fig:architecture} relies on explicit feedback loops to maintain scientific rigor. The process initiates at the \textbf{Policy-aware hybrid query planner}, which translates research intent into a structured intermediate query. If the planner encounters low-confidence mappings or policy ambiguities, it routes the candidate elements to \textbf{Human review and adjudication} (the leftward workflow loop). Following expert adjudication, the resolved mappings are pushed into the \textbf{Mapping registry} via the top-tier escalation path (Loop 2), ensuring that the registry is continuously enriched with human-validated ground truth. The registry, in turn, feeds authoritative definitions back to the query planner for future cycles. Furthermore, during federated execution, the \textbf{Protected coordination} module aggregates site-local results and routes summary statistics and audit logs back to the query planner (the bottom-up loop), allowing for iterative refinement of the query plan if cross-site variance or insufficient cohort sizes are detected. This closed-loop design ensures that AI-generated hypotheses are systematically constrained, validated, and archived.

\emph{Immutable source zone and typed anchor}.
The source zone preserves observed data in their native or losslessly normalized form, together with stable object identifiers and checksums. It is not replaced by an embedding store. The typed anchor contains the minimum structured information required to interpret and govern those objects: subject or specimen pseudonyms, event times, modalities, units, acquisition methods, study identifiers, consent and data-use categories, and provenance. Existing OMOP, FHIR, OBI, DICOM, or domain-specific structures can serve as components of this anchor. The goal is not to reduce every source to one universal schema but to ensure that policy-critical and analysis-critical facts are explicit.

\emph{Semantic representation and knowledge layer.}
Site-local services generate embeddings, terminology annotations, and graph assertions from approved source content. Different modalities may use different encoders; a single shared space is not required unless cross-modal retrieval has been validated. Every representation is linked to the source object, descriptor, model version, preprocessing pipeline, and access classification. Derived vectors inherit the sensitivity of their source because embeddings may leak attributes or support partial inversion \citep{Song2020EmbeddingLeakage,Lehman2021SensitiveClinicalBERT}.

The knowledge layer can store ontology identifiers, broader or narrower relations, synonymy, measurement-method relationships, and study-specific context. It provides structured neighborhood information to retrieval and re-ranking models and supports deterministic validation after a candidate mapping is generated.

\emph{Mapping and provenance registry.}
The mapping registry stores accepted, rejected, and unresolved correspondences. Retaining rejected candidates is useful because it prevents repeated review and supports later error analysis. The registry must distinguish machine suggestions from human-approved assertions and must record transformations separately from semantic relations. A unit conversion is not the same as concept equivalence; a many-to-one aggregation is not a synonym; and a derived phenotype is not an observed variable.

Provenance should be represented in a standard or standard-compatible form, for example by connecting source entities, transformation activities, software agents, model versions, and reviewers using W3C PROV concepts \citep{Moreau2013PROV}. This lineage supports reproducibility and permits downstream analyses to select only mappings that meet a specified review or validation status.

\emph{Hybrid query planner and validators}.
The query planner receives natural-language and structured inputs and produces a typed intermediate query representation. It retrieves candidate variables and concepts, identifies ambiguities, applies policy filters, and invokes validators for datatype, units, value domains, temporal logic, and mapping status. The planner should expose unresolved assumptions rather than silently selecting defaults. It may recommend a semantic discovery query when analytic harmonization is incomplete, but it should not compile an estimation-grade analysis from unreviewed discovery mappings.

\section{Federated Search, Learning, and Analytics}

The term \emph{federated} is frequently used for technically distinct activities. We'll clarify these to avoid potential  scientific misinterpretation or privacy risks.

\emph{Federated semantic search.}
In federated search, a query or query representation is sent to participating sites, each site searches its local catalog or vector index, and only policy-approved results are returned. Direct identifiers and raw content remain local. Depending on governance, a site may return aggregate counts, dataset-level metadata, de-identified record handles, or a ranked list of locally resolvable candidates.

Global top-$k$ retrieval is not trivial. Scores produced at different sites may not be comparable if sites use different encoders, model versions, preprocessing, or score distributions. A defensible implementation therefore uses a common frozen query encoder and site-certified index version, or it calibrates local scores using shared non-sensitive anchors. The coordinator should aggregate calibrated ranks or probabilities rather than concatenate arbitrary cosine similarities. Patient-level handles should remain site-local until a separately authorized access step occurs.

\emph{Federated statistical analysis.}
Federated analytics sends an approved statistical procedure to the data rather than moving individual-level records to a central repository. DataSHIELD illustrates this principle for privacy-aware distributed analysis \citep{Gaye2014DataSHIELD}. For an empirical-risk objective, participating sites may compute local losses or protected updates,
\begin{equation}
\hat\theta=\arg\min_{\theta}\sum_{s=1}^{S}\omega_s L_s(\theta),
\label{eq:federatedobjective}
\end{equation}
where $L_s$ is the site-specific objective and $\omega_s$ is a pre-specified weighting scheme. Alternatively, sites can return sufficient statistics, score vectors and Hessians, or site-specific estimates and variances for meta-analysis.

The crucial prerequisite is not the optimizer. It is semantic and statistical comparability of the inputs. A perfectly implemented distributed estimator can still be biased if sites apply different phenotype definitions, time windows, units, censoring rules, or inclusion criteria. The query plan must therefore bind every analytic variable to a reviewed mapping version and must record site-specific deviations. Federated execution protects locality but does not remove heterogeneity.

\emph{Federated model training.}
Federated learning trains a model from distributed local data by aggregating updates rather than centralizing records. It has substantial potential in digital health but also introduces non-identically distributed data, systems heterogeneity, governance, and attack-surface challenges \citep{Rieke2020Federated,Kairouz2021Federated}. Secure aggregation can prevent a coordinator from observing individual site or client updates under stated threat models \citep{Bonawitz2017SecureAggregation}. Differential privacy can bound the contribution of an individual record or participant when an explicit mechanism and privacy budget are specified \citep{Dwork2006DifferentialPrivacy}.

Neither method should be described as an automatic guarantee against re-identification. Federated updates, model parameters, and embeddings can leak information, and privacy protection depends on adversary assumptions, cryptographic implementation, clipping, noise, composition, cohort size, and output controls. The architecture therefore treats privacy as a measurable control plane, not as a property implied by the word ``federated.''

\section{Validation and Benchmarking Framework}

Conceptual architectures can be scientifically validated by translating them into falsifiable evaluation criteria. Validation should be conducted on data and institutions not used to select prompts, thresholds, models, or ensemble weights. Mapping ground truth should be created by at least two qualified reviewers with adjudication, explicit relation labels, and documentation of cases where no target is appropriate. Agreement among reviewers should be reported because disagreement defines an upper bound on unambiguous automation.

\begin{table}[ht]
\centering
\small
\caption{Minimum validation domains for an AI-enhanced harmonization system.}
\label{tab:validation}
\begin{tabularx}{\textwidth}{@{}P{2.8cm}Y Y@{}}
\toprule
\textbf{Domain} & \textbf{Representative measures} & \textbf{Required stress tests} \\
\midrule
Candidate retrieval & Recall@$k$\footnotemark, mean reciprocal rank, normalized discounted cumulative gain & Rare concepts, synonyms, abbreviations, sparse descriptions, unseen institutions \\
Relation classification & Precision, recall, macro-$F_1$, confusion among equivalent/broader/narrower/none & Granularity mismatch, negation, temporality, anatomy, specimen and method differences \\
Transformation validity & Exact correctness of unit, value-set, temporal, aggregation, and decomposition rules & Boundary values, missing codes, incompatible scales, one-to-many and many-to-one mappings \\
Calibration and abstention & Brier score, expected calibration error, selective risk versus coverage & Model and prompt changes, out-of-distribution data, low-prevalence targets \\
Cohort retrieval & Sensitivity, specificity, positive predictive value, chart-reviewed error categories & Cross-site transport, demographic and clinical subgroups, longitudinal edge cases \\
Analytic fidelity & Difference from reference effect estimates, confidence-interval coverage, ranking stability, reproducibility & Alternative mappings, site exclusion, missingness assumptions, temporal drift \\
Federated equivalence & Difference between federated and approved pooled or simulated reference analyses & Site dropout, unbalanced sample sizes, incompatible software versions, score calibration \\
Privacy and security & Membership, inversion, attribute-inference, prompt-injection, poisoning, and disclosure tests & Malicious inputs, repeated queries, small cells, compromised participant or coordinator \\
Operational performance & Reviewer time, cost per element, latency, index size, energy use, failure rate & Peak load, model unavailability, rollback, re-indexing, terminology updates \\
\bottomrule
\end{tabularx}
\end{table}
\footnotetext{Recall@$k$ is an evaluation metric measuring the effectiveness of a retrieval step. Out of all the truly relevant items in the entire dataset, it measures how many did the system successfully manage to include in the top $k$ retrieved results, where $k$ is the number of top candidates being evaluated, and the truth relevant items represent the total number of items that actually match the query. The retrieved relevant items are the number of those matching items that the system actually found in the top $k$ results. \(\text{Recall@k} = \frac{\text{Number of Relevant Items in Top } k}{\text{Total Number of Relevant Items}}\). The score is in $[0.0, 1.0]$. A value of 1.0 means the candidate retrieval caught every single relevant item in the dataset.}

\emph{Mapping evaluation}.
Top-$k$ recall is more informative than top-1 accuracy when the system is intended to assist a reviewer. However, high recall with a long, poorly ranked list may not reduce workload, so reciprocal-rank and review-time measures are also necessary. Exact-match scoring should be supplemented by relation-aware scoring; predicting a broader concept when an exact equivalent exists is not the same error as predicting an unrelated concept. Transformation accuracy should be evaluated separately because a correct target concept with an incorrect unit or value mapping remains analytically wrong.

Calibration is essential for automated routing. Reliability diagrams, Brier scores, and expected calibration error should be reported, but deployment thresholds should be selected from selective-risk curves that quantify error among automatically accepted cases as coverage increases. A model that abstains on difficult elements may be more useful and safer than one with slightly higher average accuracy but no reliable rejection mechanism.

\emph{Retrieval and cohort validation}.
Semantic retrieval should be validated against task-specific judgments or chart-reviewed cohorts. Generic sentence-similarity benchmarks are insufficient. For cohort discovery, sensitivity and positive predictive value should be reported at clinically meaningful operating points, together with error categories such as negation, family history, rule-out diagnoses, temporal mismatch, and documentation artifacts. Cross-institutional validation is mandatory because local abbreviations, templates, and coding practices can create strong site effects.

For multimodal retrieval, each modality and the fusion strategy should be ablated. A joint representation can appear accurate because one dominant modality supplies most of the signal. Evaluation should determine whether cross-modal matches are scientifically coherent and whether missing modalities change rankings in predictable ways.

\emph{Analytic fidelity.}
The most consequential test is whether AI-assisted harmonization changes scientific conclusions. Let $\hat\psi_{\mathrm{AI}}$ denote an estimate obtained from AI-assisted mappings and $\hat\psi_{\mathrm{ref}}$ the estimate from a manually curated reference pipeline. Analytic discrepancy may be summarized as
\begin{equation}
\Delta_{\psi}=\left|\hat\psi_{\mathrm{AI}}-\hat\psi_{\mathrm{ref}}\right|,
\end{equation}
with a pre-specified tolerance justified by the scientific context. Evaluation should include interval coverage, type-I error or false-discovery behavior when applicable, subgroup effects, sensitivity to alternative accepted mappings, and the stability of conclusions across sites. A mapping system that performs well on element-level $F_1$ can still produce biased estimates if its errors concentrate in clinically important variables or populations.

\emph{Version and drift validation}.
Every material update to an encoder, LLM, prompt template, target terminology, retrieval algorithm, or threshold can alter mappings and cohort membership. Regression tests should compare old and new outputs on a frozen benchmark, enumerate changed decisions, and require review when changes exceed a pre-specified threshold. Temporal validation should assess whether documentation and coding drift degrade performance. Model updates should never silently rewrite historical mapping assertions; new versions should create new assertions linked to their predecessors.

\section{Governance, Security, and Reproducibility}

LLMs can produce fluent but unsupported explanations, and hallucination remains a documented limitation of neural generation \citep{Ji2023Hallucination}. In a harmonization system, hallucination may take the form of a nonexistent concept identifier, an invented unit conversion, a fabricated definition, or a plausible but incorrect semantic relation. Retrieval grounding, constrained output grammars, identifier validation, and deterministic checks reduce this risk. They do not eliminate it.

Prompt injection and retrieval poisoning are additional concerns when source documents or metadata can contain adversarial instructions. Content passed to an LLM should be treated as untrusted data rather than as executable instruction. System prompts and tool permissions should be separated from retrieved content, model outputs should be schema validated, and the model should have no direct authority to change mappings, release data, or execute unrestricted code.

Embeddings and trained models should be governed as sensitive derived data. Research has demonstrated that embeddings may reveal input attributes or support partial reconstruction, and clinical language models require empirical privacy testing before release \citep{Song2020EmbeddingLeakage,Lehman2021SensitiveClinicalBERT}. Access controls, encryption, output filtering, retention limits, and privacy review should therefore apply to vector indexes and model checkpoints as well as to raw records.

\emph{Defensive Techniques Against Vector Leakage.}
To actively mitigate the risks of embedding inversion and attribute inference during federated operations, the architecture mandates specific defensive techniques. First, differential privacy (DP)
\cite{dwork2006}, DataSifting \cite{marino2019hdda,zhou2022datasiftertext}, or other data-desensitization mechanisms \cite{marino2025medical} should be applied to embeddings before they are shared in a federated query or stored in a centralized semantic catalog. By injecting calibrated Laplace or Gaussian noise into the dense vector representations, statistical obfuscation strategies, and individual record swaps that protect the joint population distribution, the system can mathematically bound the probability of reconstructing raw clinical text or genotype data from the embedding space. Second, semantic search outputs must be restricted to categorical bounds rather than returning raw cosine similarities or continuous distance metrics. For instance, instead of returning a similarity score of $0.94$, the system should return a discrete category (e.g., ``High Confidence Candidate'' or ``Top 1\%'') determined by pre-calibrated thresholds. This prevents adversaries from using precise distance metrics to execute reconstruction attacks or membership inference across multiple query iterations. Third, the system should enforce query auditing and rate-limiting to detect and block repeated semantic probing attempts that could inadvertently leak sensitive population distributions.

Reproducibility requires documentation of the data and models used. Datasheets and model cards provide useful templates for describing dataset provenance, intended uses, limitations, subgroup performance, and evaluation conditions \citep{Gebru2021Datasheets,Mitchell2019ModelCards}. Organizational risk management should cover governance, mapping, measurement, and ongoing management of AI risks, consistent with the lifecycle orientation of the NIST AI Risk Management Framework \citep{NIST2023AIRMF}. For biomedical harmonization, the minimum reproducibility package should include the source and target schema versions, mapping registry snapshot, model and tokenizer identifiers, prompt and retrieval configurations, validation set version, acceptance thresholds, software environment, query plan, and audit log.

Human oversight should be risk based rather than ceremonial. Review is most valuable for ambiguous or high-impact cases, not for randomly confirming obvious lexical matches. The system should route cases using calibrated uncertainty, relation type, novelty, downstream use, and potential harm. Review interfaces should show the complete source and target descriptors, retrieved evidence, deterministic check results, alternative candidates, and the consequences of accepting a mapping.

\section{Implementation Strategy}

A safe implementation should be incremental. The first phase is a read-only semantic catalog. Existing source data and CDMs remain authoritative, while embeddings improve discovery of datasets, variables, and documentation. This phase can be evaluated without changing analytic data.

The second phase introduces AI-assisted mapping as a recommendation service. A retrieve-and-rerank pipeline proposes CDE, terminology, or schema candidates; reviewers accept, reject, or modify relations and transformations; and decisions populate the mapping registry. No automated ETL or analytic substitution should occur until calibration and error analysis demonstrate an acceptable selective-risk profile.

The third phase enables hybrid cohort construction. Natural-language questions are compiled into transparent structured and semantic components, and candidate cohorts are validated against reference definitions. Semantic evidence can increase recall, for example by locating relevant narrative notes or imaging reports, while exact structured predicates enforce eligibility, time, and governance constraints.

The fourth phase enables federated execution. Participating sites certify common query-plan, mapping-registry, and model versions. Search results, sufficient statistics, or protected updates are returned according to a pre-approved disclosure policy. Reproducibility tests verify that the federated result agrees with an authorized pooled or simulated reference within a pre-specified tolerance.

This staged approach avoids a disruptive ``rip-and-replace'' migration. Organizations can retain investments in OMOP, FHIR, OBI, domain repositories, and local data warehouses while adding a semantic overlay. The overlay is most useful at the boundaries where structured standards are incomplete: data discovery, onboarding, concept-set development, unstructured evidence retrieval, multimodal linkage, and cross-repository search. Stable, high-value mappings discovered through repeated use can later be promoted into formal CDEs, ontology assertions, or CDM extensions.

\emph{Hardware and Operational Prerequisites.}
The deployment of this hybrid architecture necessitates careful consideration of computational infrastructure and operational trade-offs. Organizations must choose between running smaller, open-weight foundational models (e.g., Llama-3-8B, Mistral, or BioMistral) locally on institutional GPU clusters versus utilizing external API-driven large language models (e.g., GPT-4$^+$, Claude 3$^+$). Local deployment of open-weight models using inference servers like vLLM or Ollama offers superior data privacy, as Protected Health Information (PHI) and proprietary biospecimen data never leave the institutional firewall. However, this approach requires significant hardware investments (e.g., multi-GPU nodes with high VRAM), specialized MLOps personnel for model fine-tuning and maintenance, and typically yields lower raw inferencing throughput compared to commercial equivalents. Conversely, external API-driven LLMs offer state-of-the-art performance and scalability without local hardware burdens, but introduce substantial privacy risks, potential compliance violations (e.g., HIPAA, GDPR), and data sovereignty concerns. A pragmatic, tiered implementation strategy often involves utilizing external APIs for de-identified or synthetic data processing and code generation, while restricting PHI-laden semantic mapping and federated query execution strictly to locally hosted, open-weight models within a secure enclave.

\emph{Illustrative multimodal workflow}.
Consider a multi-site study seeking participants with a chronic pain phenotype, a specified imaging pattern, and an inflammatory biospecimen signature. One site may encode pain through a validated questionnaire, another through problem-list codes and notes, and a third through a locally developed form. Images may be represented by DICOM metadata and derived features, while assays use different platforms and units.

A schema-first strategy would attempt to map all variables and derived features to a common representation before search. The hybrid strategy begins with an explicit research definition and retrieves candidate elements using names, definitions, value sets, instrument metadata, and semantic representations. The system classifies each candidate relation, proposes transformations, and abstains when no adequate target exists. Investigators approve the phenotype and assay mappings, validate image retrieval on an adjudicated sample, and bind the approved versions to a federated query plan. Each site executes the plan locally and returns disclosure-controlled cohort counts and sufficient statistics. The final analysis remains structured and reproducible, but the cost of discovering and onboarding heterogeneous evidence is reduced by AI-assisted late binding.

\section{Discussion}

The architecture proposed here is an alternative to \emph{universal up-front harmonization}, not an argument for abandoning standards. CDEs, CDMs, terminologies, and ontologies encode collective scientific decisions and support reuse in ways that latent vectors cannot. Their limitations arise when every data source and future use is forced through a complete shared schema before investigators can discover what is available or determine which distinctions matter.

Modern AI enables a more adaptive division of labor. Dense and multimodal representations improve recall over heterogeneous content. LLMs can use contextual metadata to rank mappings, classify relations, propose transformations, and compile natural-language questions into inspectable plans. Retrieval grounding and constrained generation make these functions more reliable than unconstrained prompting. The emerging literature on CDE mapping, schema matching, and ontology alignment demonstrates that such pipelines are technically plausible \citep{Wang2025CDEMapper,Gilani2025CDEMapper,Liu2025Magneto,Giglou2024LLMs4OM,Song2026GenOM}. Their scientific utility, however, depends on representative evaluation, calibration, abstention, and governance.

The framework also clarifies where AI is not a substitute. It does not establish measurement invariance, resolve causal ambiguity, repair selection bias, determine the correct estimand, or make incompatible units and time windows interchangeable. It does not confer privacy on embeddings or federated updates. It cannot turn incomplete provenance into reproducible evidence. These limitations are not reasons to reject AI-assisted harmonization; they are reasons to place it inside an architecture that makes uncertainty and transformations explicit.

Several research questions remain. The first concerns benchmark design. Public schema-matching benchmarks rarely capture the full context of biomedical variables, including units, value sets, acquisition methods, longitudinal roles, and no-match cases. Multi-institutional benchmarks should therefore represent realistic ambiguity and should report reviewer disagreement. The second concerns calibrated transportability: a confidence threshold validated at one institution may not retain its meaning under different documentation or vocabulary practices. The third concerns federated semantic retrieval, for which score normalization, rank aggregation, and privacy-preserving result disclosure require more systematic study. The fourth concerns multimodal semantics. Shared representation spaces are attractive, but modality-specific uncertainty and missingness must remain visible. The fifth concerns lifecycle cost. Re-indexing, model updates, reviewer effort, and audit requirements should be measured alongside predictive performance.

A further limitation of the present article is that it specifies a reference architecture and evaluation protocol but does not report a completed implementation or empirical comparison. Its claims should therefore be interpreted as design requirements and testable hypotheses. A rigorous demonstration would compare schema-first, vector-only, LLM-only, and hybrid pipelines on held-out institutions; measure both element-level accuracy and downstream analytic fidelity; conduct privacy and adversarial testing; and quantify reviewer time and operating cost. Such evaluation is necessary before the architecture is used for decision-grade or regulated applications.

\section{Conclusion}

Biomedical data integration should not be framed as a choice between rigid schemas and unconstrained AI. The scientifically viable alternative is a layered system that delays semantic commitment where flexibility is valuable and enforces explicit structure where reproducibility is essential. In this system, immutable source data and a typed governance anchor preserve the observational record; embeddings and foundation models enable semantic discovery; retrieval-augmented LLMs propose relation-aware mappings and query plans; ontologies, rules, and statistical validators test those proposals; a versioned registry records accepted transformations and uncertainty; and federated executors perform approved searches and analyses without unnecessary movement of raw data.

The central boundary is use dependent. AI-generated similarity may be sufficient to discover a relevant dataset. It is not sufficient to pool measurements, estimate an effect, or support a clinical or regulatory decision. By distinguishing these levels and by requiring calibrated abstention, provenance, protected federation, and downstream analytic validation, hybrid neuro-symbolic architectures can reduce the burden of data onboarding and expand access to unstructured and multimodal evidence without sacrificing the rigor that structured biomedical standards were created to provide.

\section*{Acknowledgments}

This work was supported by SOCR colleagues and the University of Michigan. Partial funding was provided by NSF (2611649, 1916425, 1734853, 1636840) and NIH (R01MH121079, R01MH126137, R41TR004515, T32GM141746, U54DE035412). None of the funding agencies played a role in this study.

\newpage

\bibliographystyle{unsrtnat}
\bibliography{bibtex}

\end{document}